\documentclass[aps,pre,twocolumn,superscriptaddress,showpacs,longbibliography]{revtex4-1}
\def\enquote#1{#1}
\usepackage{graphicx,amsbsy,amsmath,epsfig,float}
\usepackage{amssymb,latexsym,wasysym,pifont,mathrsfs}
\usepackage{comment,verbatim,multirow,array,sidecap,color}
\usepackage{mwe}

\usepackage{lineno,setspace,soul,cancel,enumerate,amsmath,mathtools}
\usepackage[normalem]{ulem}
\usepackage[T1]{fontenc}

\usepackage{titlesec}
\usepackage{xcolor}

\newcommand{\sscom}[1]{\textcolor{magenta}{{\bf SS:} #1}}
\newcommand{\rmcom}[1]{\textcolor{red}{{\bf RM:} #1}}
\newcommand{\spmcom}[1]{\textcolor{violet}{{\bf SPM:} #1}}
\newcommand{\todo}[1]{\textcolor{red}{{\bf Todo:} #1}}
\preprint{APS/123-QED}

\usepackage{hyperref}
\hypersetup{
    colorlinks=true,
    citecolor=blue,
    linkcolor=blue,
    urlcolor=blue
}

\begin{document}

\title{The Role of Confinement  and Persistence  on the Fluidization of Active Amorphous Solids}
\author{Shiv Prakash Mishra}
\affiliation{Jawaharlal Nehru Centre for Advanced Scientific Research, Jakkur Campus, Bengaluru, 560064, India}

\author{Rituparno Mandal}
\affiliation{Soft Condensed Matter Group, Raman Research Institute, Bengaluru 560080, India}
\author{Srikanth Sastry}
\affiliation{Jawaharlal Nehru Centre for Advanced Scientific Research, Jakkur Campus, Bengaluru, 560064, India}

\begin{abstract}
We investigate, through computer simulations, the fluidization of a model active amorphous solid in a range of confinement geometries,  focusing on how confinement size, shape, and persistence time of active forces jointly govern fluidization. Whereas for small persistence times, fluidization is suppressed analogously to the glass transition in confined liquids, for large persistence times the active force required for fluidization becomes strikingly non-monotonic with system size, as well as the anisotropy of the confinement geometry, suggesting the emergence of a dynamical length scale that competes with the confinement size. The system size at which fluidization is most facile scales with persistence time as a power law with exponent $\sim 0.6$, at variance with  expectations based on earlier work. These results highlight the role of confinement size and geometry in determining fluidization of active solids, with implications, {\it{e.g.}}, for biological assemblies in confined spaces. 
\end{abstract}


\maketitle

\textit{Introduction \textemdash} Collective behavior and self-organization are common in natural systems that operate far from equilibrium, sustained by a continuous flow of energy and matter to and from their surroundings~\cite{noneq, sriram, RevModPhys.85.1143, RevModPhys.88.045006, cates2026}.
Active matter, composed of interacting self-propelled particles~\cite{sriram,RevModPhys.85.1143,RevModPhys.88.045006}, has emerged as an important class of such nonequilibrium systems, with examples in nature spanning a remarkable range of length scales,  from molecular motors~\cite{RevModPhys.69.1269} and the cytoskeleton inside living cells, to bacterial colonies~\cite{JULICHER20073,PhysRevLett.92.118101}, epithelial tissues~\cite{Bi2015DensityIndependentRigidity,maxbi2016,PhysRevX.11.041037}, animal groups~\cite{Cavagna2014BirdFlocks}, to name a few. Active systems have become a major focus of non-equilibrium physics because of their complex and rich collective behavior, and novel instabilities and fluidization behaviour ~\cite{cates2015motility,vicsek_flock,toner_tu,Mandal2020_extreme,activeturbulence,sriram_active_solid_1,sriram_active_solid_2,sriram_active_solid_3,Davoyan2026}. 
Specifically, dense assemblies of active particles have attracted considerable attention over the last decade, with a focus on their glassy dynamics ~\cite{doi:10.1073/pnas.1010059108} and the "jamming-unjamming" transitions they exhibit ~\cite{maxbi2016}.
Active glasses have been investigated extensively through computer simulations~\cite{Shaebani2020ComputationalModels, Janssen_2019,C5SM02950C,berthier_softmat_2016,Berthier_2017,berthier_JCP_2019} in the last decade. They consist of active Brownian particles driven by active forces of magnitude $f$, which reorient over a persistence time $\tau_p$.
Extensive studies have investigated the fluidization of active glasses and demonstrated that active driving can significantly modify both the structural relaxation~\cite{Janssen_2019,C5SM02950C,Mandal2020,doi:10.1073/pnas.1721324115, Mandal_2022, PhysRevE.84.040301,10.1039/c7sm01909b} and the mechanical response~\cite{effc-tempRM-PNAS-2021,Goswami2025,Sharma2025}.
\begin{figure}
    \centering
\includegraphics[width=\columnwidth]{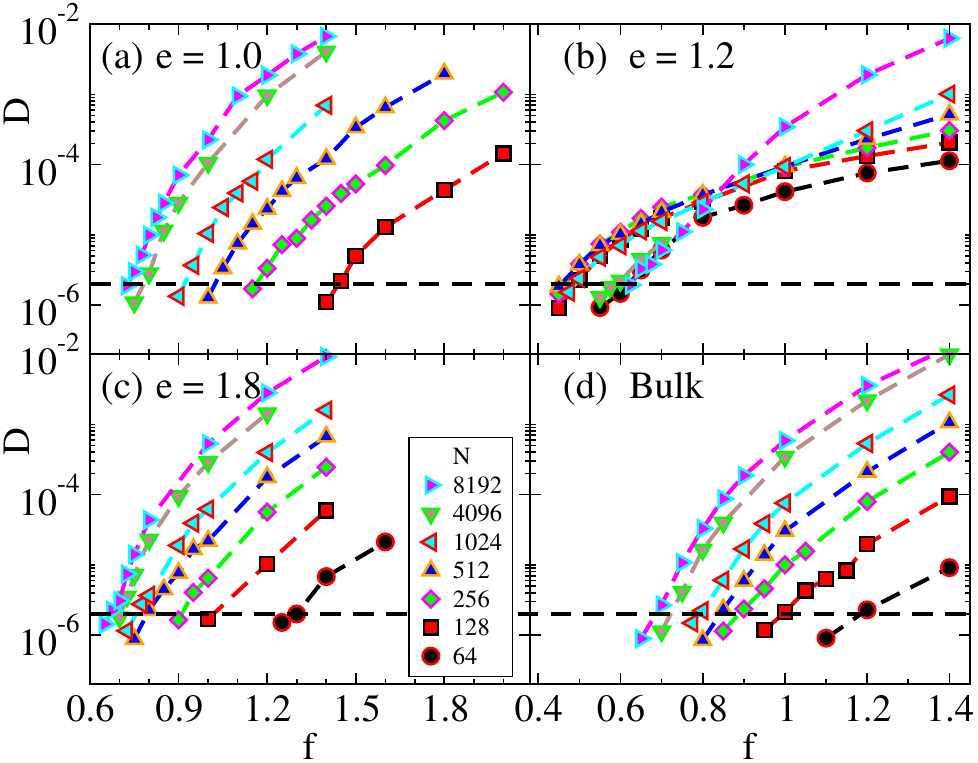}
    \caption{Diffusivity as a function of the active force ($f$) for $\tau_p=10^{2}$ for different system sizes with legends common for all plots mentioned in (c). Diffusivity data for (a) circular confinement with aspect ratio $e=1.0$ (b) slightly elliptic confinement   $e=1.2$, and (c) strongly elliptic confinement $e=1.8$, and (d) for unconfined (PBC) or bulk case. The horizontal dashed line in each panel is at at $D^{*}=2\times10^{-6}$ (in LJ units) which we determines the fluidization force $f_{\mathrm{ic}}$ we report.}
\label{fig:lowtaup_fludization}
\end{figure}
\begin{figure*}
    \centering
    \includegraphics[width=\linewidth]{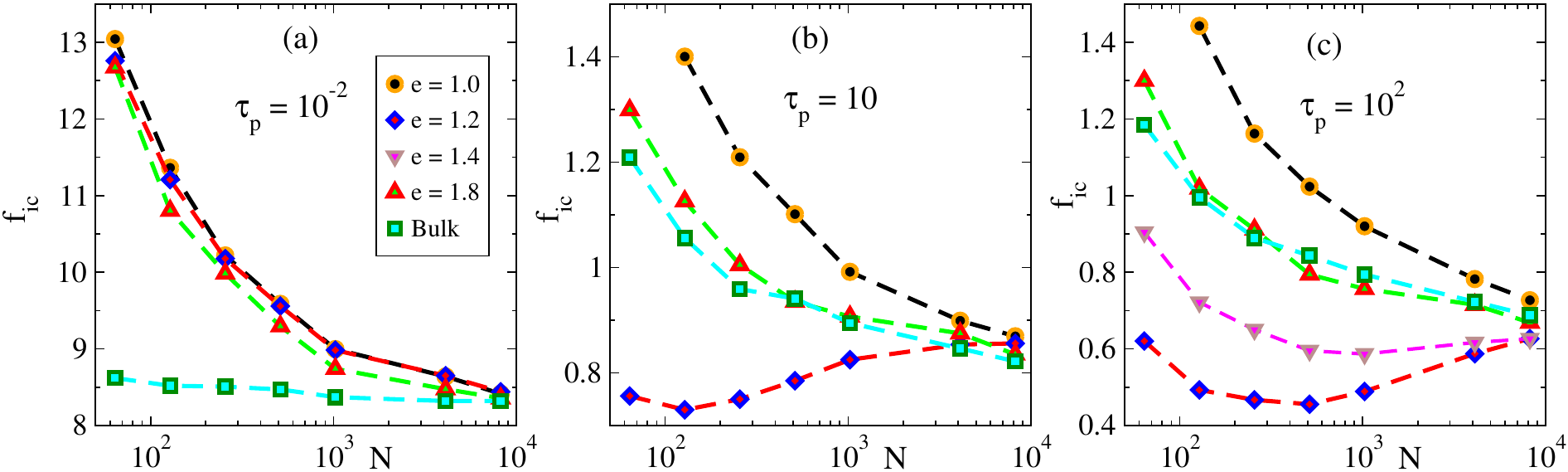}
    \caption{Fluidization force $f_{\mathrm{ic}}$ versus system size $N$ for different persistence times ($\tau_p=10^{-2},10$ and $10^2$) with legends common for all plots mentioned in (a). The fluidization forces $f_{\mathrm{ic}}$ are extracted using the isochronal diffusivity criterion from the diffusivity versus activity ($D$ vs $f$) curves, for different system sizes and persistence times. (a) For small persistence time ($\tau_p=10^{-2}$) we see a monotonic decrease of $f_{\mathrm{ic}}$ as a function of system size $N$ for all types of confinement, as well as for the the bulk system . (b) This trend remains the same for $\tau_p=10$, for $e=1.0, 1.8$ and the bulk case, but not for $e=1.2$. (c) For $\tau_p=10^2$, $f_{\mathrm{ic}}$ decreases mono-tonically for  $e=1.0, 1.8$ and the bulk case but is non-monotonic for $e=1.2$ and $e=1.4$. The minimum in the fluidization force (seen in $e=1.2$) shifts to larger system size with increasing persistence time $\tau_p$.}
    \label{fig:fluidization_taup10}
\end{figure*}

 Active solids, especially biological ones, rarely exist without confining boundaries that influence their properties. Cells in tissues, bacteria in microchannels and the crowded cytoplasm are all confined to small, bounded regions. Understanding how finite size and shape of the confinement change their behavior is therefore essential for understanding a wide range of real active glasses. 
 Although the effects of confinement on thermal glasses have been extensively investigated~\cite{Alcoutlabi2005,Keddie_1994,Alcoutlabi2005,Nugent-colloidal-glass,Scheidler2004,MittalPRL-2006,mittal_layeringPRL-2008,Smandal2014,Varnik2016,Napolitano2026,Watanabe2011}, how confinement influences the fluidization of active glasses is arguably underexplored.  In particular, it remains unclear how persistent active forces interact with the geometry of the confinement to determine the onset or the nature of fluidization. Unlike thermal glasses, where relaxation is governed by thermal activation, active glasses are assoicated with persistent nonequilibrium driving that fundamentally alter structural relaxation~\cite{Liesbeth_non_monotonic_cage} and barrier-crossing mechanisms~\cite{activated_escape_woillez_prl2019,activated_escape_lorenzo-jcp-2021}. Confinement generally produces a monotonic shift in the glass transition temperature $T_g$ with system size, with the direction of the shift (an increase or a decrease) set by the wall–sample interactions; non-monotonic behavior can nevertheless emerge under atomic-scale confinement due to layering effects on the nano-scale~\cite{mittal_layeringPRL-2008,Smandal2014}. Keeping in mind a generic situation where non-attractive confinement leads to an enhancement of $T_g$ with a decrease in confinement size, it is of interest to understand if the presence of active forces may lead to qualitatively new effects. 

In this work, we investigate the fluidization of confined active glasses in which we systematically tune both the size and  shape of the confinement. 
We examine how the force required to fluidize the system depends on the system size ($N$), confinement aspect ratio ($e$), and persistence time ($\tau_p$). By comparing bulk and confined systems over a broad range of persistence times, we identify distinct fluidization regimes governed by the interplay of activity and confinement. In the low-persistence limit, where active systems may be treated as thermal systems with an effective-temperature,  our results exhibit trends consistent with previous studies of confined thermal glasses~\cite{Watanabe2011}. In contrast, at larger persistence times, where the effective-temperature mapping breaks down, confinement produces qualitatively different fluidization behavior, with striking non-monotonic dependence system size and geometry. 
These results demonstrate that the fluidization of active glasses is controlled not only by the strength or persistence of the activity but also by the geometry of confinement, revealing a rich interplay between persitence of the driving, finite-size effects, and anisotropy of the confinement. We offer a preliminary explanation of the observations by computing free areas ~\cite{sastry_pre1,sastry_pre2,SASTRY_free_vol_1998} and their dynamics, which we show correlate with the observed non-monotonicity with confinement shape.

\textit{Model and Methods \textemdash} The two dimensional active glasses which we simulate, both subject to periodic boundary conditions (bulk), and in confinement within smooth elliptical walls of varying aspect ratio (e), are 65:35 binary mixtures interacting via the Kob-Andersen LJ potential \cite{KABMLJ_1995_1,KABMLJ_1995_2,Scheidler2004}, for system sizes from $N = 64$ to $N = 8192$. In each case, the minimum local energy configurations (inherent structures) obtained from liquid configurations equilibrated at temperature $T_p = 1.0$ and number density $\rho = 1.2$ (reduced units are used throughout) are used as initial configurations. Athermal active dynamics simulations are performed with the active Langevin equations of motion (referred to also as active Brownian particle (ABP) dynamics): 

\begin{align*}
    \dot{\mathbf{p}}_i &= -\gamma \mathbf{p}_i + \sum_{j \neq i} \mathbf{f}_{ij} + f\,\hat{\mathbf{n}}_i \\
    \dot{\mathbf{r}}_i &= \mathbf{v}_i \equiv \frac{\mathbf{p}_i}{M}, \qquad
    \dot{\theta}_i = \xi_i^{r}
\end{align*}
where $\mathbf{r}_i$ and $\mathbf{p}_i$ denote the position and momentum of the $i^{th}$ particle, $M$ the mass. $\mathbf{f}_{ij}$ are forces from the interparticle interactions. The orientation of the active force with magnitude $f$ on the $i^{th}$ particle, $\theta_i$, evolves subject to noise $\xi_i^{r}$ with zero mean and variance $\langle \xi_i^{r}(t)\,\xi_j^{r}(t') \rangle = 2\,\tau_p^{-1}\,\delta_{ij}\,\delta(t - t')$ where $\tau_p$ is the persistence time of the active force. We characterize the dynamics by mean squared displacements (MSD), and correspondingly diffusivities, subtracting displacements arising from global reorientation (in the case of confined systems). To investigate the role of structural heterogeneity in the fluidization of the active glasses, we compute the free areas of individual particles \cite{sastry_pre1,SASTRY_free_vol_1998}, and their time evolution through their autocorrelation functions. Further details may be found in the End Matter. 


\textit{Results \textemdash} The diffusivity as a function of the active force magnitude $f$ are shown in Fig.~\ref{fig:lowtaup_fludization} for different confinement geometries ($e = 1.0$, $1.2$ and $1.8$)  as well as the bulk case (periodic boundary conditions), for a range of system sizes at persistence time $\tau_p = 10^2$. Fig.~\ref{fig:lowtaup_fludization} also illustrates how the fluidization force $f_{\mathrm{ic}}$ is determined. 
We begin by examining the low-persistence limit, where the dynamics of active Brownian particles maps onto an effective thermal system. This regime serves as a useful reference for comparing the fluidization behavior of confined active glasses with that of thermal glasses, and allows us to identify the persistence time beyond which the effective-temperature description breaks down. We then investigate how increasing persistence modifies the roles of confinement and finite-size effects on the fluidization transition.

\textit{Small $\tau_p$:} In the limit of vanishing persistence time, a system of active Brownian particles reduce to an equivalent thermal system with an effective temperature given by $T_{\rm eff} = \frac{1}{2}f^2 \tau_p$. Although this mapping is widely used ~\cite{eff-temp-palacci-prl2010,effective-temp-szamel-pre-2014,foodor-prl-2016-how-far-from-equi,Berthier2013natphy,effc-tempRM-PNAS-2021,Mandal_2022,Mandal2020_extreme}, 
the range of persistence times over which it remains quantitatively valid has not been systematically established, which we first investigate.  
We compute the ratio of the measured kinetic energy to the effective-temperature prediction as a function of $\tau_p$ (see Supplemental Material). 
Systematic deviations emerge from the theoretical prediction for $\tau_p\gtrsim10^{-2}$, indicating a breakdown of the effective-temperature description for $\tau_p$ larger than $10^{-2}$ which we use as the upper limit value for the effective thermal regime. 

\begin{figure}
\includegraphics[width=\linewidth]{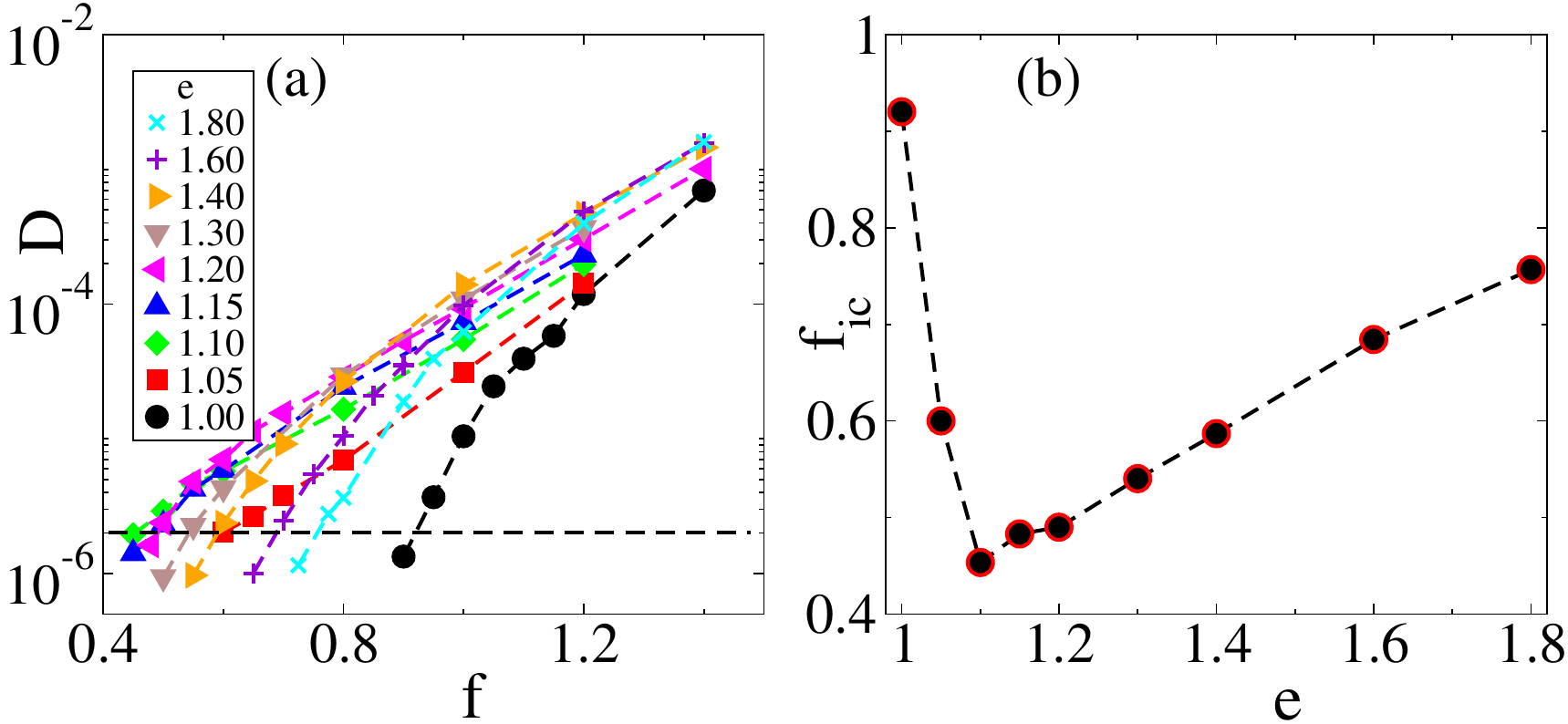 }
    \caption{(a) Diffusivity as a function of active force magnitude for several confinement geometries. The isochronal fluidization force $f_{\mathrm{ic}}$ is extracted from these curves as the value of $f$ at which the diffusivity reaches a prescribed threshold (indicated by the dashed horizontal line). (b) The resulting $f_{\mathrm{ic}}$ values as a function of aspect ratio $e$. Strikingly, $f_{\mathrm{ic}}$ has a non-monotonic dependence on confinement geometry and exhibits a minimum  near $e = 1.10$.}  \label{fig:shape_dependece}
\end{figure}
The fluidization force obtained from the isochronal diffusivity criterion is shown in Fig.~\ref{fig:fluidization_taup10}(a) for $\tau_p=10^{-2}$. Both the bulk and confined systems exhibit a monotonic decrease in the fluidization force with increasing system size, indicating that larger systems fluidize more readily. 
Confinement, however, significantly raises the fluidization threshold: for all confined geometries studied, a larger active force is required to reach the same diffusivity as in the bulk, demonstrating that confinement suppresses fluidization in the effective-thermal regime. As the system size increases, the difference between bulk and confined systems gradually diminishes, indicating that the influence of the confining boundary becomes negligible in the thermodynamic limit. 

\textit{Intermediate $\tau_p$:}
At moderate persistence ($\tau_p=10$), the effective-temperature description is no longer applicable, and the nonequilibrium nature of the active dynamics becomes evident. The fluidization force obtained from the isochronal criterion is shown in Fig.~\ref{fig:fluidization_taup10}(b). The bulk system and the strongly anisotropic confinement ($e=1.8$) both exhibit a monotonic decrease in the fluidization force with increasing system size, similar to the behavior observed in the low-persistence regime. 
Notably, the more anisotropic confinement ($e=1.8$) consistently yields a larger fluidization threshold than the bulk, suggesting that confinement geometry plays an essential role in determining the relaxation dynamics of active glasses. 
\begin{figure}
    \centering
    \includegraphics[width=\linewidth]{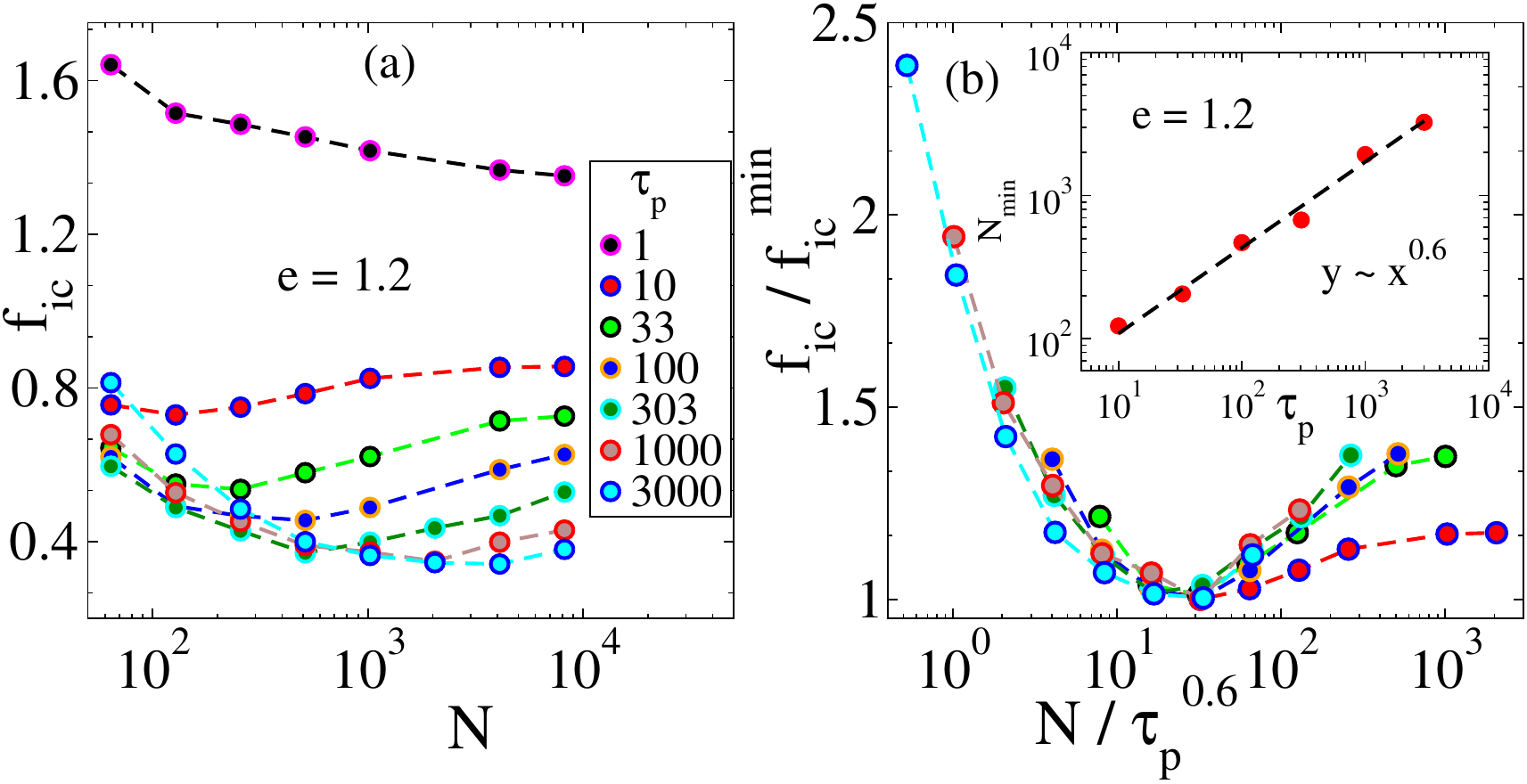}
    \caption{Fluidization behavior of the weakly anisotropic confinement ($e = 1.2$) across a range of persistence times $\tau_p \in [1, 3\times10^3]$. (a) As persistence time increases, the minimum in the 
   fluidization force on system size shifts towards larger system sizes. (b) Rescaling both axes appropriately yields a collapse of all data onto a single curve for system sizes smaller than the location of the minimum. (Inset) The system size at the minimum, $N_{\mathrm{min}}$, exhibits power-law scaling with persistence time, $N_{\mathrm{min}} \sim \tau_p^{\,0.6}$.}
    \label{fig:scaling_nmin}
\end{figure}
In contrast, the weakly anisotropic confinement ($e=1.2$) exhibits qualitatively different behavior: the fluidization force, excluding the smallest system, \emph{increases} monotonically with system size, implying that smaller confined systems fluidize more readily than larger ones. This trend is opposite to that observed in both the bulk system and the more anisotropic confinement, indicating that activity fundamentally alters the finite-size dependence of fluidization in nearly isotropic geometries. The upturn observed for the smallest size investigated, further, indicates that the size dependence is overall non-monotonic. Finally, simulations of the limiting circular geometry reveal a fluidization threshold exceeding that of even the $e = 1.8$ case, indicating that the dependence of fluidization on boundary curvature is nontrivial and cannot be accounted for by geometric anisotropy alone. Fully resolving this behavior will require a more detailed investigation of the interplay between activity, boundary curvature (or geometry), and confinement size.

\textit{Large $\tau_p$:} For large persistence time ($\tau_p=10^2$), the influence of active driving becomes even more pronounced (see Fig.~\ref{fig:fluidization_taup10}(c)). Both the bulk system and the strongly anisotropic confinement ($e=1.8$) continue to exhibit a monotonic decrease in the fluidization force with increasing system size. However, the difference between them narrows considerably compared to the intermediate-persistence regime, indicating that increasing persistence affects these  geometries in opposing ways.

The most striking behavior is again observed for the weakly anisotropic confinement ($e=1.2$), where the fluidization force exhibits a clear non-monotonic dependence on system size, in contrast to the monotonic trends seen in the other geometries. This suggests the emergence of an additional length scale that competes with the confinement size. Whether this length scale originates from collective active correlations or from curvature-induced structural organization remains an open question and will be investigated in future work. To demonstrate that this behavior is not specific to $e = 1.20$, we also present results for $e=1.40$, which display a qualitatively similar but weaker non-monotonic size dependence. 

\noindent \textit{Dependence of fluidization force on confinement shape ($e$) and $\tau_p$:} We next investigate how the confinement shape influences the fluidization force by fixing the persistence time ($\tau_p = 10^2$) and system size ($N=1024$) while varying the aspect ratio over the range $e \in [1.00,  1.80]$. Fig.~\ref{fig:shape_dependece} reveals a non-monotonic dependence of the fluidization force on the aspect ratio, with a minimum 
near $e = 1.10$. The origin of this minimum needs to be investigated in further detail. 
Next, to examine how the non-monotonic size dependence of fluidization force is affected by the persistence time, we perform simulations for the confinement geometry $e = 1.20$ across a  range of persistence times $\tau_p = 1$
to $3 \times 10^3$. Fig.~\ref{fig:scaling_nmin} (a), shows $f_{\mathrm{ic}}$ as a function of system size $N$ for each value of $\tau_p$, revealing a clear non-monotonic dependence on system size for $\tau_p \geq 10$, with the position of the minimum shifting systematically toward larger $N$ as $\tau_p$ increases. 

To quantify this shift, we estimate the system size at which $f_{\mathrm{ic}}(N)$ exhibits a minimum, and the corresponding $f_{\mathrm{ic}}^{\mathrm{min}}$, by performing a spline fit to the data. 
As shown in the inset of Fig.~\ref{fig:scaling_nmin}(b), $N_{\mathrm{min}}$ grows with $\tau_p$ and is well described by a power law with exponent $\approx 0.6$, indicating that the system size associated with minimum fluidization force is set by the persistence time. We note that based on recent analyses of dynamical length scales in active systems~\cite{henkes_scale}, the expected value of the exponent is $1$. The origin of the scaling we observe therefore may have an alternate explanation that needs to be identified. 
Next, we examine whether the overall shape of the fluidization-force curves is described by a common scaling function, by plotting the fluidization force $f_{\mathrm{ic}}$ normalized by the minimum value $f_{\mathrm{ic}}^{\min}$ against the system size scaled by $\tau_p^{0.6}$. The resulting scaled curves are shown in Fig.~\ref{fig:scaling_nmin} (b), displaying reasonable scaling collapse for sizes smaller than $N_{min}$. 

\begin{figure}
    \centering
    \includegraphics[width=\linewidth]{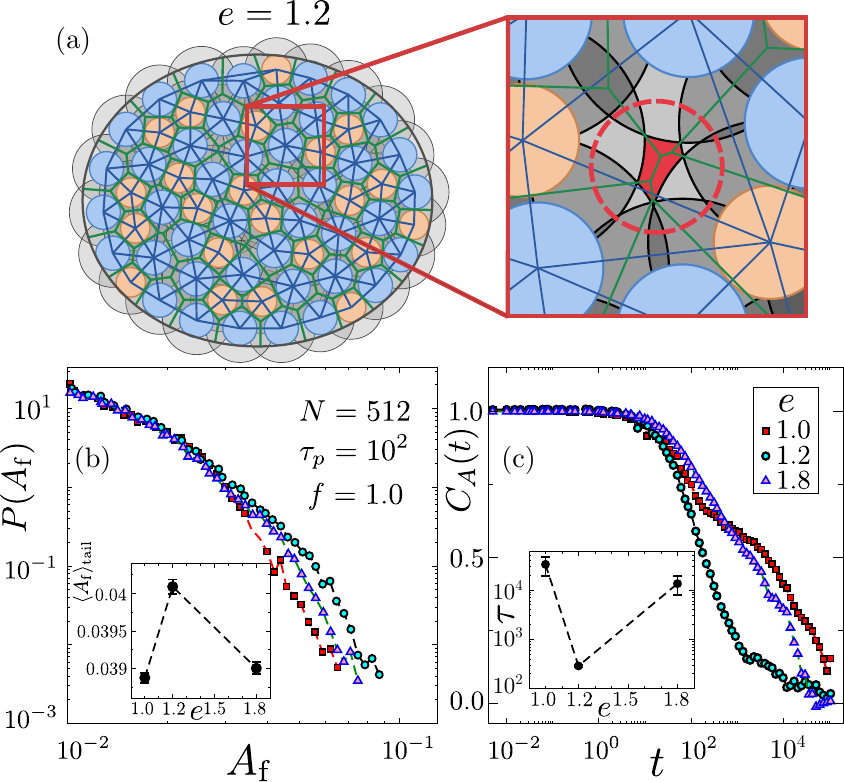}
    \caption{(a) Snapshots of the system $e=1.2$  showing the particles with the exclusion radii of the particle removed (shown in the zoomed version) and the free area of particle removed is shown in zoomed version red regions. (b) Free area distribution plotted for three aspect ratios $e=1.0, 1.2$ and $1.8$, for $\tau_p = 10^2$ and $f = 1$.  Inset shows the corresponding variations in the mean free area $\langle A_{\rm f} \rangle$. (c) Free area relaxation dynamics plotted as a function of time for the same three aspect ratios $e=1.0, 1.2$ and 1.8.}
    \label{fig:defects}
\end{figure}

Intuitively, the observed nonmonotonic fluidization behaviour with respect to confinement shape may be understood in terms of, on the one hand, the  global rotational modes induced by active forces which become increasingly hindered as shape anisotropy increases, and on the other, the creation and movement of defects that may arise for any finite anisotropy, which may facilitate fluidization. In order to assess if such a scenario has merit, we consider the free areas (see Fig.~\ref{fig:defects}(a) for a schematic) of individual particles (computed using methods in \cite{sastry_pre1,SASTRY_free_vol_1998}, as explained further in the Appendix), and quantify their dynamics by computing their autocorrelation function. In Fig.~\ref{fig:defects}(b), we show the free area distribution for $N = 512$, $\tau_p = 10^2$ and $f = 1$ (for which the system is fluid for all confinement geometries considered), which exhibits clear differences in the tails that are nonmonotonic in confinement shape.  The inset shows the mean free area calculated considering only the tail of the distribution, with $A_{\rm f} \geq 0.03$, which is largest for the intermediate anisotropy with $e = 1.2$.  In Fig.~\ref{fig:defects}(c), we show the relaxation of the free area for different confinement geometries. The corresponding relaxation times, shown in the inset, are minimum for $e = 1.2$. The non-monotonicity with confinement anisotropy of the prevalence of large free areas,  as well as their dynamics, are both supportive of a role for poorly packed regions inducing faster reorganization dynamics, and eventually to fluidization. It will be of great interest to pursue this line of analysis more rigorously.

\textit{Conclusion \textemdash} In this work, we have systematically investigated the influence of confinement on the fluidization of dense active glasses. Using simulations of active Brownian particles confined within elliptical confinemet, we examined how the fluidization threshold depends on persistence time, confinement geometry, and system size. By comparing confined systems with their bulk counterparts, we demonstrated that the interplay between activity and confinement gives rise to rich finite-size behavior that lies beyond an equilibrium framework. In the low-persistence regime, where the effective-temperature description remains valid, the confined systems exhibit trends consistent with those reported for thermal glasses (a quantitative comparison with the thermal case is provided in the Supplementary Material). The fluidization force decreases monotonically with increasing system size, while confinement shifts the transition to higher active forces, indicating that confined glasses are more resistant to fluidization than their bulk counterpart. 

At intermediate persistence, the weakly anisotropic confinement ($e=1.2$) exhibits a finite-size dependence opposite to that observed in both the bulk and the strongly anisotropic confinement ($e=1.8$), demonstrating that activity fundamentally alters how the confinement geometry influences fluidization. At even larger persistence times, the same geometry develops a pronounced non-monotonic dependence of the fluidization force on system size, whereas both the bulk and the more anisotropic confinement retain a monotonic trend. These observations reveal that the response of active glasses depends not only on the magnitude of activity but also sensitively on the geometry of the confining boundary and the persistence time. We find that the system size at minimum fluidization scales with persistence time as a power law, although the resulting exponent differs from that expected based on recent analyses of dynamical length scales in active systems~\cite{henkes_scale,Abbaspour2024,legthscale-prl-2020-caprini,Szamel_2021-length-scale}. 

Overall, our results demonstrate that confinement cannot be viewed merely as a finite-size effect in active systems. Instead, confinement geometry, boundary curvature, and persistent active driving collectively determine the fluidization mechanism. These findings provide new insight into the nonequilibrium physics of confined active glasses and may be relevant for understanding dense active matter in biological environments, including cellular assemblies and tissues, where confinement and activity coexist. An important direction for future work is to identify the dynamical correlation length associated with the fluidization transition and to establish how it couples to confinement geometry.

\begin{acknowledgments}
We acknowledge Gareth Alexander, Varghese Babu, Himangsu Bhaumik, Mike Cates, Zory Davoyan, Sriram Ramaswamy and Anton Souslov for useful discussions and comments on the manuscript. S.P.M. and S. S. acknowledge support from the National Supercomputing Mission facility (PARAM Rudra at CDAC Bengaluru) for computational resources. R.M. acknowledges support from the ANRF, India, through PMECRG (project ANRF/ECRG/2024/002036/PMS).  S.S. acknowledges support from the Royal Society  through a Wolfson Visiting Fellowship.


\end{acknowledgments}






\clearpage
\appendix*

\onecolumngrid

\begin{center}
\section*{End Matter}
\vspace{0.2cm}
\hrule 
\end{center}
\twocolumngrid


\textit{Model and Methods \textemdash} We simulate active glasses both in the bulk (PBC) and under elliptical confinement, where the size and the aspect ratio ($e$) of the ellipse serve as main control parameters. For all the simulations, we have used a Kob-Andersen binary mixture Lennard Jones (KA-BMLJ) glass in two dimensions~\cite{KABMLJ_1995_1,KABMLJ_1995_2}. Following Refs.~\cite{bruning2009glass,shiladitya_stokes}, the number ratio of particles was chosen to be $N_A:N_B= 65:35$ with fixed number density $\rho = 1.2$. For our study we simulated system sizes ranging from $N = 64$ to $8192$. The interaction potential is of the form
\begin{equation*}
    \phi_{\alpha\beta}(r_{ij}) =
    \begin{cases}
        4\epsilon_{\alpha\beta} \left[ \left( \dfrac{\sigma_{\alpha\beta}}{r_{ij}} \right)^{12} - \left( \dfrac{\sigma_{\alpha\beta}}{r_{ij}} \right)^6 \right], & r_{ij} \leq r_c^{\alpha\beta} \\
        0, & r_{ij} > r_c^{\alpha\beta}
    \end{cases}
\end{equation*}
where $\alpha,\beta \in \{A,B\}$ denote the species of particles $i$ and $j$. Here $r_{ij}=|\bf{r}_i-\bf{r}_j|$  and  $\bf{r}_i$, $\bf{r}_j$ are the position vectors of the $i$ th and the $j$ th particles respectively. The parameters $\sigma_{\alpha \beta}$ and $\epsilon_{\alpha \beta}$ represent interaction diameter and energy scale, respectively. Reduced units are used throughout, with $\sigma_{AA}$ being the length scale, $\sqrt{M\sigma^2_{AA}/\epsilon_{AA}}$ the time scale,  and $\epsilon_{AA}$ the energy scale, where M is the particle mass. 
The parameters were chosen according to Refs.~\cite{KABMLJ_1995_1,KABMLJ_1995_2} $\frac{\epsilon_{AB}}{\epsilon_{AA}} = 1.5$, $\frac{\epsilon_{BB}}{\epsilon_{AA}} = 0.5$, $\frac{\sigma_{AB}}{\sigma_{AA}} = 0.8$ and $\frac{\sigma_{BB}}{\sigma_{AA}} = 0.88$. The potential is truncated at $r_c^{\alpha\beta} = 2.5 \sigma_{\alpha \beta}$ for computational efficiency. For the case of confinement, we have elliptical boundary with constant shape (characterized by the aspect ratio $e$) and size. 
Each particle, when in proximity to the boundary, interacts with a fictitious wall modelled by a truncated Lennard-Jones potential  where the wall specific-parameters are $\epsilon^{\alpha}_{\rm w} = 0.5 \epsilon_{\alpha \alpha}$, $\sigma^{\alpha}_{\rm w} = 0.5 \sigma_{\alpha\alpha}$, and $r^c_{\rm w} = 3.0 \sigma_{AA}$ with  $\alpha$ denoting the type of the particle which is in contact with the wall. The method we employ for computing the instantaneous distance of each particle from the confinement boundary is described in ~\cite{Goswami2025}. We use an integration time step of $dt =5 \times 10^{-3}$ for all simulations. 
We use the $\mathrm{BAOAB}$ integration scheme~\cite{leimkuhler2013rational,Goswami2025} for the MD runs. Each independent run has a run length of $2.5 \times 10^5$ (where the number of MD steps are $5 \times 10^7$), and the measurements are taken in steady state after ignoring a transient of $0.5 \times 10^5$. 

\textit{Sample preparation \textemdash} We prepared poorly annealed glasses using the following protocol. We first equilibrate the system in the liquid state at high temperature, $T = 2.5$ for $t=10^3\tau$. The system is then equilibrated at the parent temperature $T_p = 1.0$ for both bulk and confined systems for $t=2.5*10^5\tau$.  We generate bulk samples using fixed number, constant volume and constant temperature $(NVT)$ molecular dynamics with a Nos\'{e}-Hoover thermostat in LAMMPS~\cite{LAMMPS}. Inherent structures and their energies are obtained via conjugate gradient energy minimization. For confined samples, we follow a similar protocol with a Langevin thermostat at constant volume and shape. The corresponding inherent structures were obtained from FIRE minimization~\cite{Fire_2} of the equilibrated configurations generated at $T_p=1.0$. We use 16 independent samples for system-sizes from 64 to 1024 and 8 independent samples for system sizes 2048, 4096 and 8192, for ensemble averaging.

\textit{Active dynamics \textemdash} 
The prepared glasses are subjected to active driving governed by the equations given in the main text, where the friction parameter $\gamma$ set to $1$.
The interaction force $\mathbf{f}_{ij}$ is derived from the pairwise potential between the particles as $\mathbf{f}_{ij} = -\nabla \phi_{\alpha \beta}(\mathbf{r}_{ij})$. Active forces of constant magnitude $f$ act along the direction $\hat{\mathbf{n}}_i = (\cos\theta_i, \sin\theta_i)$, where $\theta_i$ is subject to diffusive dynamics with a persistence time $\tau_p$ as described in the main text.
The dynamics are studied in the athermal limit; there is no translational thermal noise.

\textit{Dynamical Observables  \textemdash} To identify the onset of fluidization, we calculate the mean-squared displacement (MSD), averaged over independent realizations and multiple time origins,
\begin{equation*}
    \langle |\Delta {\bf{r}}|^2 \rangle = \left\langle \frac{1}{N} \sum_{i=1}^N |{\bf{r}}_i(t) - {\bf{r}}_i(0)|^2  \right\rangle.
\end{equation*}
Confined glasses can exhibit global rotational motion and this collective motion contributes to the particle displacement without reflecting structural relaxation. It must be removed before computing dynamical observables such as the MSD and the overlap function ~\cite{Goswami2025,shibaCRMSD-prl-2016,Kumar2014-scientificreport-2014}. 
To remove the contribution of global rotation, particle coordinates are first mapped onto a circular geometry and aligned by applying the optimal rotation matrix $R(\theta_{m})$, where the best-fit angle $\theta_{m}$ is determined by minimizing the root mean square deviation, $\theta_{m}=\arg\min_{\theta} \left\langle \left(r_i(t)-R(\theta)r_i(t-\Delta t)\right)^2\right\rangle$. The rotation-corrected positions are then obtained as $r_i^*(t)=r_i(t)-R(\theta_{m})r_i(t-\Delta t)$ . The corrected coordinates are then mapped back to the original elliptical geometry, and the MSD is computed. The long-time diffusivity is obtained from the linear regime of the MSD, $\langle |\Delta r(t)|^2\rangle = 2dDt,$ where $d=2$ is the spatial dimension. For each set of control parameters, the onset of fluidization is identified using an isochronal criterion: the critical active force $f_{\mathrm{ic}}$ is defined as the value at which the long-time diffusivity reaches $D^* = 2\times10^{-6}$ (in LJ units).

\textit{Free Area \textemdash} To understand the distinct behaviour observed for the confinement geometry with $e = 1.20$, we investigated the free area available to individual particles for different confined geometries. To calculate the free area, we followed the method proposed by Sastry \textit{et al.}~\cite{SASTRY_free_vol_1998,sastry_pre1,sastry_pre2}. We computed the free area distribution for different particles at a fixed system size of $N = 512$, persistence time $\tau_p = 10^2$, and active force $f = 1.0$, considering different confinement geometries. These parameters were chosen because they exhibit the most prominent differences in the system behaviour across the different geometries. In addition, we investigated the relaxation dynamics of the free area by computing its time correlation function, defined as
\begin{equation*}
    C_{A}(t) = \frac{\langle \delta A_{{\rm f} i}(t)\,\delta A_{{\rm f} i}(0) \rangle}{\langle \delta A_{{\rm f} i}(0)^2 \rangle},
    \qquad
    \delta A_{{\rm f}i}(t) = A_{{\rm f} i}(t) - \langle A_{\rm f} \rangle
\end{equation*}
where $A_{{\rm f}i}(t)$ is the free area of the $i^{th}$ particle at time t.


\clearpage
\appendix
\onecolumngrid
\begin{center}
    \LARGE \textbf{Supplemental Material: The Role of Confinement  and Persistence  on the Fluidization of Active Amorphous Solids} \\[0.5cm]
    \large Shiv Prakash Mishra$^1$, Rituparno Mandal$^2$ and Srikanth Sastry$^1*$ \\[0.3cm]
    \small $^1$Jawaharlal Nehru Centre for Advanced Scientific Research, Jakkur Campus,  Bengaluru, 560064, India\\
    \small $^2$Soft Condensed Matter Group, Raman Research Institute, Bengaluru 560080, India\\
    \small \texttt{sastry@jncasr.ac.in}
\end{center}
\vspace{1cm}


\renewcommand{\theequation}{S\arabic{equation}}

\renewcommand{\thefigure}{S\arabic{section}}

\renewcommand{\thesection}{S\arabic{section}} 
\renewcommand{\thesubsection}{S\arabic{section}-\Alph{subsection}}
\setcounter{section}{0} 
\setcounter{subsection}{0} 
\setcounter{figure}{0} 
\setcounter{equation}{0} 
\setcounter{page}{1}
\counterwithin{figure}{subsection}
\renewcommand{\thefigure}{S\arabic{section}-\Alph{subsection}}

\section{Diffusivity Data}
\subsection{Diffusivity Data for $\tau_p = 10^{-2}$}
\begin{figure}[!htbp]
\centering
\includegraphics[width=0.5\linewidth]{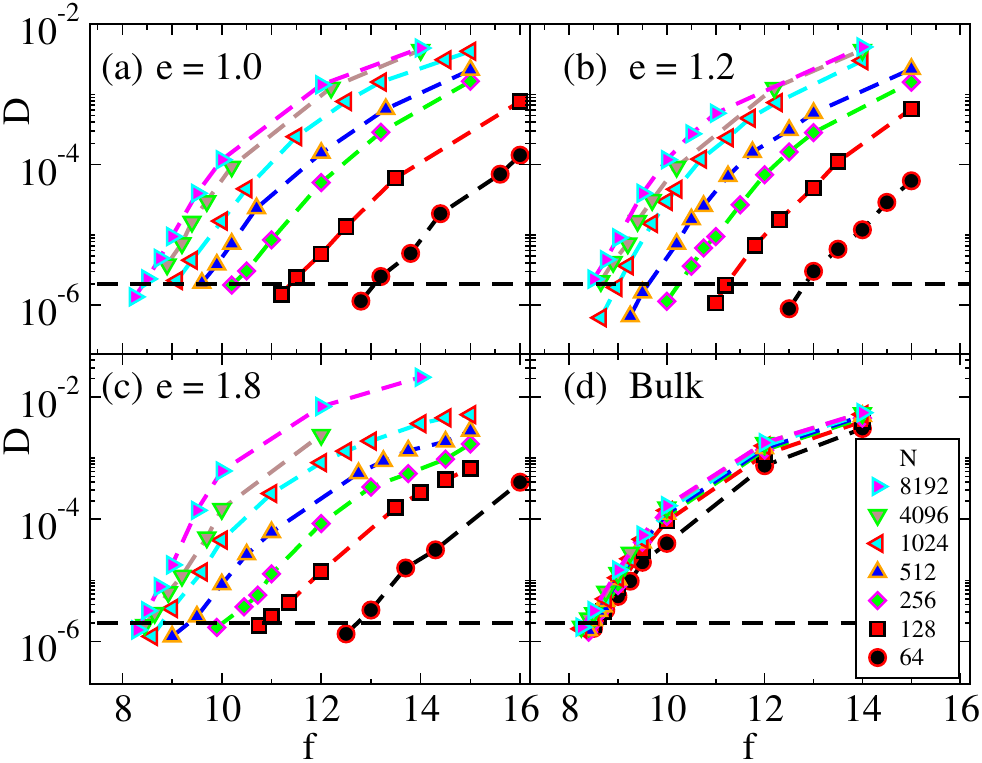}
\caption{Diffusivity as a function of the active force ($f$) for $\tau_p=10^{-2}$ for different system size with legends common for all plots mentioned in (d). Diffusivity data for (a) circular confinement $e=1.0$ (b) slightly elliptic confinement   $e=1.2$, and (c) strongly elliptic confinement $e=1.8$, and (d) for the bulk case (PBC).}
\label{fig:D_vsf_taup0-01}
\end{figure}

\subsection{Diffusivity Data for $\tau_p = 10$}
\begin{figure}[!htbp]
\centering
\includegraphics[width=.5\linewidth]{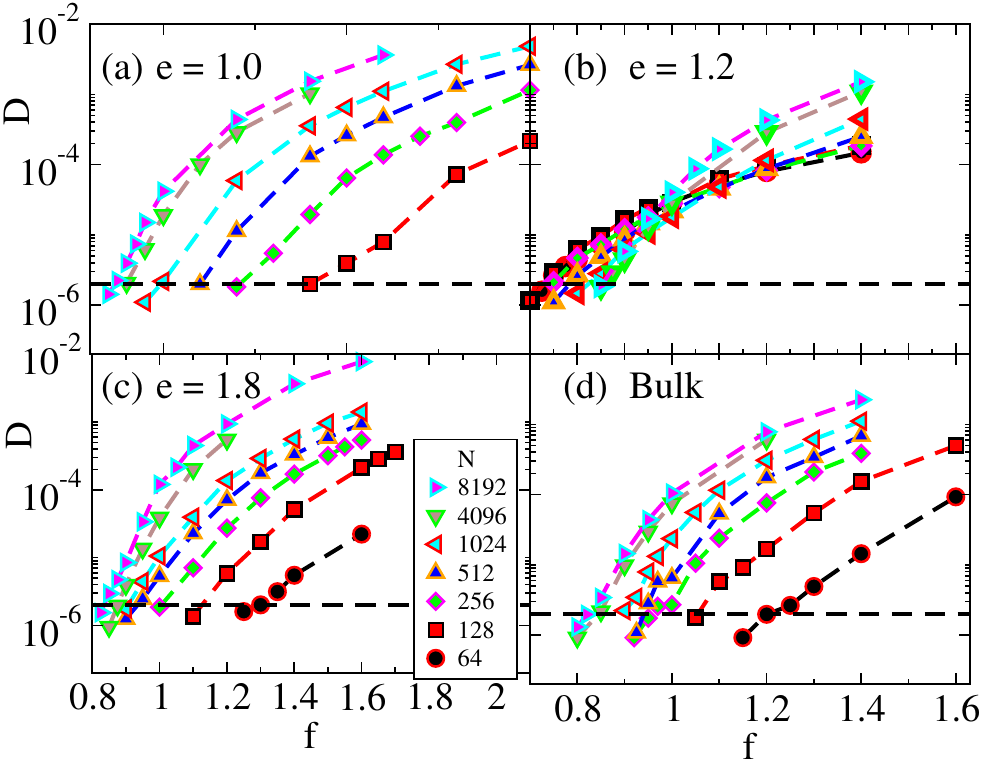}
\caption{Diffusivity as a function of the active force ($f$) for $\tau_p=10$ for different system size with legends common for all plots mentioned in (c). Diffusivity data for (a) circular confinement $e=1.0$ (b) slightly elliptic confinement   $e=1.2$, and (c) strongly elliptic confinement $e=1.8$, and (d) for the bulk case (PBC).}
\label{fig:D_vsf_taup10}
\end{figure}

\newpage
\section{Effective thermal limit}
\begin{figure}[!htbp]
\centering
\includegraphics[width=0.45\linewidth]{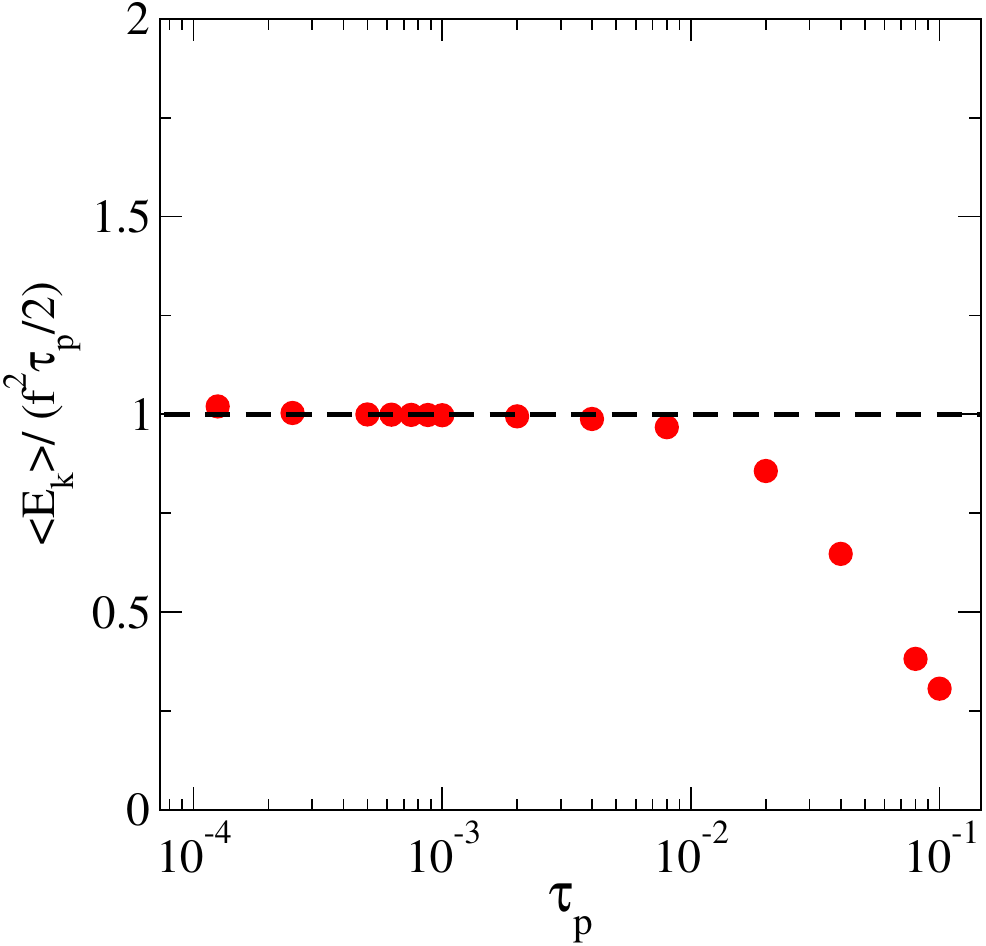}
\caption{Effective temperature, $T_{\mathrm{eff}}$, as a function of persistence time for the bulk system ($N=1024$). The black dashed line represents the theoretical prediction for an athermal active Brownian particle, ($T_{\mathrm{eff}}=\frac{1}{2} f^2 \tau_p$), while the red symbols denote the values obtained from the kinetic energy in the simulations.}
\label{fig:effective_temperature}
\end{figure}

We performed simulations of the bulk system ($N = 1024$) over a wide range of persistence times, $\tau_p$, and estimated the effective temperature from the kinetic energy of the active particles. For an athermal active Brownian particle, the effective temperature is expected to follow $T_{\mathrm{eff}}=\frac{1}{2} f^2 \tau_p$. Fig.~\ref{fig:effective_temperature} compares the theoretical prediction with the effective temperature extracted from the simulations. The numerical results are in excellent agreement with the theoretical expression in the small-persistence-time regime. As $\tau_p$ increases, systematic deviations from the effective-temperature prediction become apparent, indicating the breakdown of the mapping between active dynamics and an equivalent thermal system.

\subsection{Diffusivity Data for thermal simulation}

\begin{figure}[!htbp]
\centering
\includegraphics[width=0.5\linewidth]{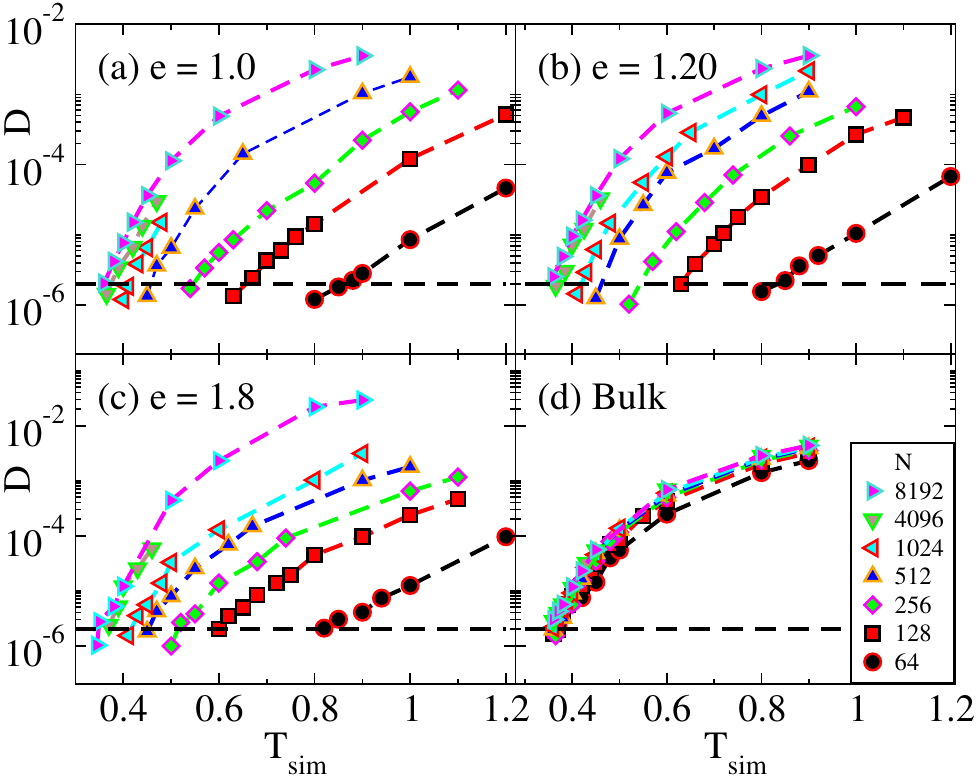}
\caption{Diffusivity as a function of the simulation temperature ($T_{\rm sim}$) for different system size with legends common for all plots mentioned in (d). Diffusivity data for (a) circular confinement $e=1.0$ (b) slightly elliptic confinement   $e=1.2$, and (c) strongly elliptic confinement $e=1.8$, and (d) for the bulk case (PBC).}
\label{fig:thermal_Diffusivity}
\end{figure}

\subsection{Comparison with the effective-temperature description in the small-persistence-time limit}

\begin{figure}[!htbp]
\centering
\includegraphics[width=.6\linewidth]{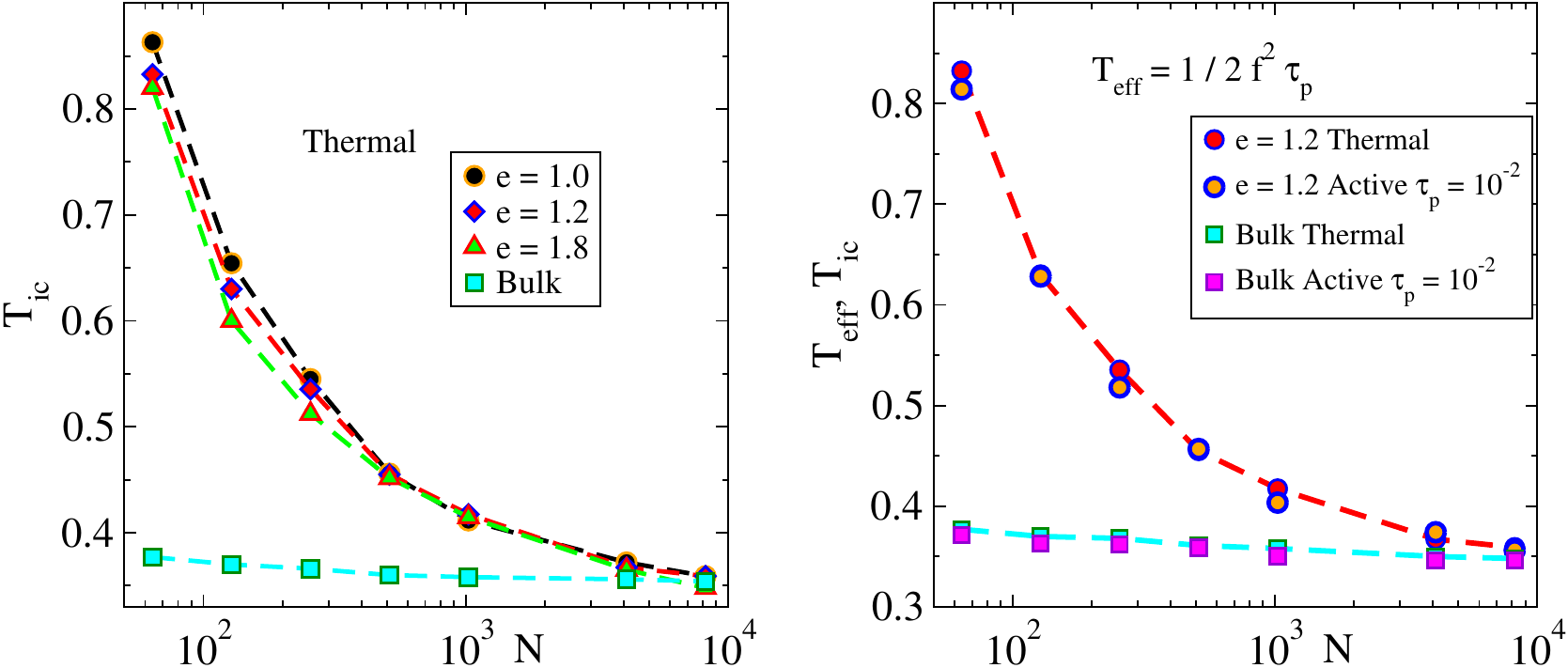}
\caption{Validation of the effective-temperature mapping in the small-persistence-time regime ($\tau_p=10^{-2}$). Left panels: The isochronal fluidization temperature, ($T_{\mathrm{ic}}$), is determined from these curves. Right panel: Comparison between the effective temperature, ($T_{\mathrm{eff}}=\frac{1}{2} f_{\mathrm{ic}}^2 \tau_p$), obtained from active simulations and the corresponding ($T_{\mathrm{ic}}$) extracted from thermal simulations. The close agreement confirms that active dynamics at ($\tau_p=10^{-2}$) can be accurately described by an effective thermal picture.}
\label{fig:combined_plot}
\end{figure}

To validate the effective-temperature mapping, we performed thermal simulations for each confinement geometry and system size over a range of temperatures and determined the isochronal fluidization temperature, $T_{\mathrm{ic}}$. From the active simulations at persistence time of $\tau_p=10^{-2}$, and its corresponding isochronal active force, $f_{\mathrm{ic}}$, we find effective temperature for the active system was then obtained using $T_{\mathrm{eff}}=\frac{1}{2} f_{\mathrm{ic}}^2 \tau_p $. The left panels of Fig.~\ref{fig:combined_plot} show the ($T_{\mathrm{ic}}$) which are extracted from the isochronal values temperature of Fig.~\ref{fig:thermal_Diffusivity}. The right panel compares $T_{\mathrm{eff}}$, obtained from the active simulations, with the corresponding $T_{\mathrm{ic}}$ for different system sizes for confinement geometries $e =1.2$ and bulk. The excellent agreement between the two quantities demonstrates that, for $\tau_p=10^{-2}$, the active system can be described by a thermal system with appropriate effective temperature. This validates the use of the effective-temperature mapping in the small-persistence-time regime, where the active dynamics closely resemble those of thermal Langevin dynamics.

\section{Structural relaxation of confinement $e = 1.20$}
To quantify structural relaxation, we compute the self-overlap function,
\begin{equation*}
    Q(t)=\frac{1}{N}\sum_{i=1}^{N}
    q\left(\left|\vec{r}_i(t)-\vec{r}_i(0)\right|\right),
\end{equation*}
where the overlap parameter $q(r)$ is defined as
\begin{equation*}
    q(r)=
    \begin{cases}
        1, & \text{if } r \leq a = 0.3,\\
        0, & \text{otherwise}.
    \end{cases}
\end{equation*}

with a cutoff distance of $a=0.3$. This value approximately corresponds to the lengthscale of the cage, as observed in the MSD. The structural relaxation time, $\tau_{\alpha}$, is obtained by fitting a stretched exponential function to the decay of the overlap function. The anomalous finite-size dependence observed for the confinement with $e=1.2$ motivates a closer examination of its structural relaxation dynamics. We therefore analyze the structural relaxation time, $\tau_{\alpha}$, for both the low-persistence ($\tau_p=10^{-2}$) and high-persistence ($\tau_p=10^2$) regimes.
\\
In the effective-thermal regime ($\tau_p=10^{-2}$), the relaxation time exhibits the same qualitative system-size dependence reported previously for thermally driven glasses~\cite{doi:10.1073/pnas.0811082106}. Smaller confined systems relax more slowly than larger systems ~\cite{Watanabe2011}, consistent with the increase in the corresponding fluidization threshold. The behavior changes qualitatively at large persistence. Far above the fluidization transition, where the system is well within the fluidized state, the relaxation time decreases monotonically with increasing system size. However, as the active force approaches the fluidization threshold, $\tau_{\alpha}$ develops a pronounced non-monotonic dependence on system size. Both the smallest and the largest systems relax slower than intermediate-sized systems, indicating that the anomalous fluidization behavior of the slightly elliptic  confinement ($e=1.2$) is directly reflected in its structural relaxation dynamics. The emergence of this non-monotonic relaxation suggests the presence of a characteristic dynamical length scale that becomes comparable to the confinement size near the fluidization transition. Identifying the origin of this length scale will be an important direction for future investigations.

\begin{figure}[!htbp]
\includegraphics[width=.6\linewidth]{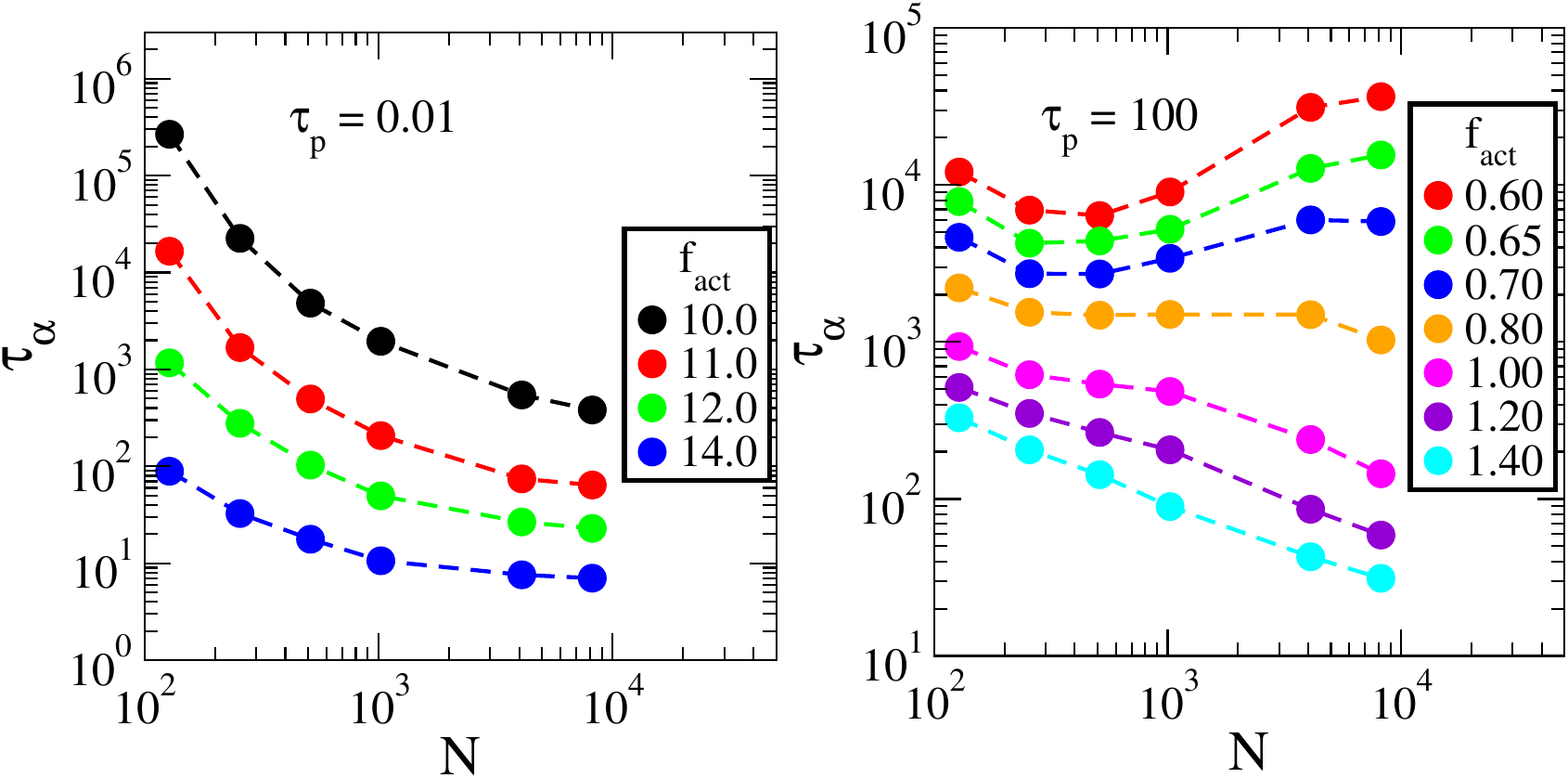}
\caption{ Structural relaxation time, $\tau_{\alpha}$, as a function of system size for different active forces at (a) low persistence, $\tau_p=10^{-2}$, and (b) high persistence, $\tau_p=10^2$, for the confinement geometry with aspect ratio $e=1.2$. In the effective-thermal regime ($\tau_p=10^{-2}$), the relaxation time exhibits a monotonic increase with decreasing system size, consistent with the behavior of thermally driven confined glasses. In contrast, at large persistence the relaxation dynamics become non-monotonic near the fluidization transition, indicating the emergence of an additional dynamical length scale associated with persistent active motion. }
\label{fig:taualpha}
\end{figure}

\end{document}